\documentclass[11pt,letterpaper]{article}

\usepackage[utf8]{inputenc}
\usepackage[T1]{fontenc}
\usepackage{lmodern}
\usepackage{amsmath,amssymb,amsthm,mathtools}
\usepackage[letterpaper,margin=1in]{geometry}
\usepackage{graphicx}
\usepackage{microtype}
\usepackage[mathlines]{lineno}
\usepackage{hyperref}
\hypersetup{hidelinks}

\newtheorem{theorem}{Theorem}
\newtheorem{lemma}{Lemma}

\newcommand{\GT}{\textnormal{\textsc{Grid Tiling}}}
\newcommand{\MWU}{\textnormal{\textsc{Maximum-Weight $k$ Boxes Union}}}
\newcommand{\MWX}{\textnormal{\textsc{Maximum-Weight $k$ Boxes Symmetric Difference}}}
\newcommand{\1}{\mathbf{1}}
\newcommand{\calA}{\mathcal{A}}
\newcommand{\calC}{\mathcal{C}}
\newcommand{\calF}{\mathcal{F}}
\newcommand{\Pcore}{P_{\mathrm{core}}}
\newcommand{\Wcore}{W_{\mathrm{core}}}
\newcommand{\Tu}{T_{\cup}}
\newcommand{\Tx}{T_{\triangle}}

\newcommand{\decisionbox}[4]{%
  \par\addvspace{.5\baselineskip}\noindent
  \begingroup\setlength{\fboxsep}{6pt}%
  \fbox{\begin{minipage}{\dimexpr\linewidth-2\fboxsep-2\fboxrule\relax}
    \raggedright\setlength{\parindent}{0pt}\setlength{\parskip}{2pt}%
    {\scshape #1}\par\smallskip
    \textbf{Input:} #2\par
    \textbf{Parameter:} #3\par
    \textbf{Question:} #4%
  \end{minipage}}\endgroup\par\addvspace{.5\baselineskip}}

\title{Parameterized Hardness of Maximum-Weight\\ Symmetric Difference and Union of $k$ Boxes}
\author{
Luis H. Herrera\thanks{\emph{Corresponding author}. Departamento de Inform\'atica y Computaci\'on, Universidad Tecnol\'ogica Metropolitana, Jos\'e Pedro Alessandri 1242, \~{N}u\~{n}oa, Santiago de Chile 7800002, Regi\'on Metropolitana, Chile, {\tt luis.herrerab@utem.cl}, https://orcid.org/0000-0001-7338-7611.}
\and
Pablo P\'erez-Lantero\thanks{Departamento de Matem\'atica y Ciencia de la Computaci\'on, Universidad de Santiago de Chile (USACH), Las Sophoras 173, Santiago de Chile, Regi\'on Metropolitana, Chile, {\tt pablo.perez.l@usach.cl}, https://orcid.org/0000-0002-8703-8970.}
}
\date{}

\begin{document}
\maketitle

\begin{abstract}
Let $P$ be a set of $n$ points in the plane with positive and negative weights, and let $k$ be a positive integer. We study the problems of selecting $k$ axis-aligned rectangles (boxes) so as to maximize the total weight of the points that lie in their symmetric difference, or in their union. Both problems can be solved in $n^{O(k)}$ time, and whether this dependence on $k$ can be avoided was left open. We show that it cannot, unless $\mathrm{FPT}=\mathrm{W[1]}$: both problems are W[1]-hard with respect to $k$, even when all coordinates and weights are integers of absolute value $O(n)$. The main difficulty is the symmetric difference. In the usual approach, heavy points of large positive and large negative weight force every box of a good solution into a prescribed position; this works for the union, but under the symmetric difference a heavy negative point that is covered twice costs nothing, so the boxes of a good solution need not resemble the intended ones at all. We overcome this by a counting argument along the boundary of a frame of heavy points, which shows that every box must cross the frame between opposite sides, followed by an exchange argument that replaces all boxes at once by canonical ones without changing which points are covered an odd number of times.
\end{abstract}


\section{Introduction}

Covering problems are among the most studied problems in computational geometry: given a set of points, the goal is to select a small number of simple geometric objects, such as lines, disks, or axis-aligned rectangles, that cover the points, or the most valuable part of them. Many of these problems are NP-hard when the number of objects is part of the input; see, for example,~\cite{bereg,domsikdar}. Understanding their computational complexity is therefore a central question, and in particular their parameterized complexity with respect to the number $k$ of selected objects~\cite{cygan,gkw}: can they be solved in $f(k)\cdot n^{O(1)}$ time, or must $k$ appear in the exponent of $n$? In this paper we answer this question for two problems in which $k$ axis-aligned rectangles are selected in a weighted point set. Such problems arise naturally in exploratory data analysis, where an analyst may want to describe where observations of a target class are concentrated relative to a reference class. Suppose each observation records the temperature and pressure of a production run and whether the run produced a defect. An axis-aligned rectangle, or \emph{box}, specifies a range of temperatures and a range of pressures, so the records it selects have a simple description in the original variables. For example, giving a defective run weight $+1$ and a normal run weight $-1$ makes the weight of a box the excess of defective over normal runs within those ranges. Finding a box of maximum weight is the \textsc{Maximum-Weight Box} problem; it can be solved in $O(n^2)$ time~\cite{barbay}, and it is closely related to bichromatic and statistical discrepancy~\cite{agarwal,dobkin} and to the maximum box problem of data analysis~\cite{eckstein}.

\begin{figure}[t]\centering
\includegraphics[page=1,scale=1]{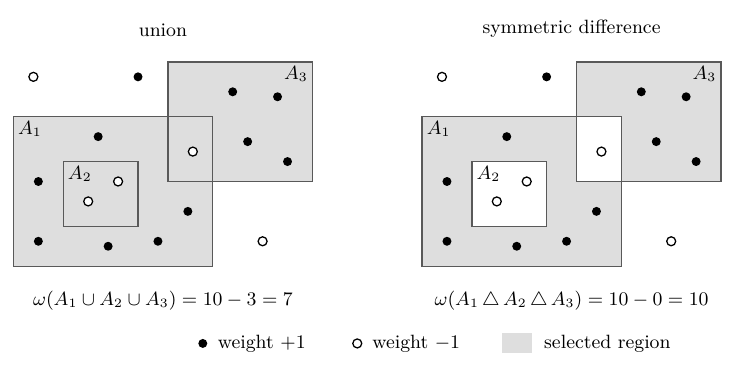}
\caption{The two objectives for the same boxes and points of weight $\pm1$. Points covered twice count in the union but not in the symmetric difference.}
\label{fig:objectives}
\end{figure}

A single box is often not sufficient to describe the data. More general regions with a short description are obtained by selecting $k$ boxes $A_1,\dots,A_k$, each a range rule, and combining them~\cite{weighted}; problems with two boxes have been studied under several objectives~\cite{arkin,cortes,dobkin}. We study the two central combinations (Figure~\ref{fig:objectives}). In the \emph{union} objective a point counts if it lies in at least one box, as in the classification of bicolored point sets by few boxes~\cite{bereg,cortes}. In the \emph{symmetric difference} objective a point counts if it lies in an odd number of boxes: each box that contains a point changes whether the point is selected, so the selected region may have holes, and two nested boxes already describe a rectangular annulus. The distinction matters for optimization: two boxes may both cover a point of large negative weight without paying its penalty under the symmetric difference, whereas the union still pays it.

Formally, a \emph{box} is a closed axis-aligned rectangle with nonempty interior. For a finite set $P$ of points in the plane with integer weights $\omega\colon P\to\mathbb{Z}$ and a region $Q$ of the plane, let $\omega(Q)=\sum_{p\in P\cap Q}\omega(p)$. For a family $\calA=(A_1,\dots,A_k)$ of boxes, which need not be distinct, we write $\bigcup\calA=A_1\cup\dots\cup A_k$ and $\triangle\calA=A_1\triangle\cdots\triangle A_k$. The two problems studied in this paper are defined as follows.

\decisionbox{Maximum-Weight $k$ Boxes Union}
{A finite set $P$ of points in the plane with rational coordinates, weights $\omega\colon P\to\mathbb{Z}$, and integers $k\ge1$ and $T$.}
{$k$.}
{Is there a family $\calA$ of $k$ boxes such that $\omega(\bigcup\calA)\ge T$?}

\decisionbox{Maximum-Weight $k$ Boxes Symmetric Difference}
{A finite set $P$ of points in the plane with rational coordinates, weights $\omega\colon P\to\mathbb{Z}$, and integers $k\ge1$ and $T$.}
{$k$.}
{Is there a family $\calA$ of $k$ boxes such that $\omega(\triangle\calA)\ge T$?}

We mention in passing that asking for exactly $k$ boxes is the same as asking for at most $k$ boxes, because a box that is disjoint from $P$ can always be added to a family. Negative weights are essential: if all weights are nonnegative, one box that contains $P$ is optimal for both objectives. Finally, both objectives depend only on which points of $P$ each box contains. As there are finitely many such patterns, both objectives attain their maximum, and our hardness results apply to the maximization versions as well.

\paragraph{Related work.} For fixed $k$ both problems are polynomial: there are only $O(n^4)$ combinatorially different boxes, and the algorithm of~\cite[Theorem~4]{weighted} runs in $O(n^{2k})$ time. Whether $k$ must appear in the exponent of $n$, that is, whether the problems are fixed-parameter tractable with respect to $k$, was left open in~\cite{weighted}. \GT{}~\cite{marx05,marx07} is the standard source of W[1]-hardness for geometric problems~\cite{cygan,gkw}. Closest to our setting are problems parameterized by the number of objects in the solution: stabbing axis-parallel rectangles with $k$ axis-parallel hyperplanes chosen from a given set is W[1]-hard in dimension at least three~\cite{domsikdar} and in the plane~\cite{domfellows}, and separating red from blue points with $k$ lines is W[1]-hard~\cite{bonnet}. There the objects are candidates or lines, whereas our boxes are placed freely, and this passage is not automatic: covering points by rectangle boundaries is W[1]-hard with candidates but FPT with free placement~\cite{kundu}. The union objective generalizes \textsc{Boxes Class Cover}~\cite{bereg}, which is NP-hard~\cite{bereg}; our reduction does not produce instances of that form, so it does not settle its parameterized complexity. Backurs, Dikkala, and Tzamos~\cite{backurs} gave fine-grained lower bounds for finding a single maximum-weight box in $\mathbb{R}^d$ for constant~$d$, based on the hardness of \textsc{Max-Weight $k$-Clique}. Two of their tools reappear in our reduction: a point of very large weight forces the box to contain it~\cite[Section~3.1]{backurs}, and weights given by mixed differences of a function, placed at the four corners of a grid cell with signs $+,-,-,+$, make the weight of a box telescope to a value of that function~\cite[Sections~3.2 and~4.2]{backurs}. Their results concern a single box and lower bounds of the form $N^{d-\varepsilon}$
for $N$ points in fixed dimension~$d$; ours concern the number $k$ of boxes in the plane, and neither result implies the other. With several boxes, new difficulties arise. Our cell gadgets need additional correction points, because each cell is crossed by two different boxes. More importantly, under the symmetric difference a point of large negative weight that is covered twice costs nothing, so heavy points can no longer confine the individual boxes of a solution (see the example at the beginning of Section~\ref{sec:xor}). Handling this requires the counting and exchange arguments of Section~\ref{sec:xor}, which have no counterpart for a single box.

\paragraph{Our contribution.} We show that \MWU{} and \MWX{} are W[1]-hard when parameterized by $k$, even when all coordinates and weights are integers of absolute value $O(n)$ (Theorems~\ref{thm:union} and~\ref{thm:xor}). Hence, unless $\mathrm{FPT}=\mathrm{W[1]}$, neither problem can be solved in $f(k)\cdot n^{O(1)}$ time, which answers the question of~\cite{weighted}, and the hardness does not come from large weights or high precision. As our reduction is polynomial and \GT{} is NP-hard when the grid size is part of the input~\cite[Theorem~14.28]{cygan}, both problems are also NP-hard when $k$ is part of the input.

The cell gadgets of our reduction follow a standard pattern; the technical contribution of the paper is the treatment of the symmetric difference, where the standard confinement argument breaks down. On a technical level, both results use one reduction from \GT{}, whose solutions consist of one value per column and one per row of an $r\times r$ grid. We encode them by $k=2r$ boxes, one long vertical box per column and one long horizontal box per row, whose thickness is the chosen value. Where two such boxes cross, a gadget of $O(q^2)$ points, weighted by the mixed second differences of the indicator of the allowed pairs, rewards exactly the allowed pairs. The difficulty is the converse, since the boxes of a solution may be placed anywhere. For the union, a frame of heavy positive points (anchors) and heavy negative points (guards) confines every box to the corridor of one column or row. For the symmetric difference this fails, because a guard covered twice costs nothing. Instead we count along the boundary of the frame: each box changes the covered pattern there at most four times, while the anchors and guards force $8r$ changes, so every one of the $2r$ boxes must cross the frame between opposite sides. A one-dimensional exchange argument then replaces the vertical boxes, all at once, by intended ones without changing which points are oddly covered, and likewise for the horizontal boxes.

The rest of this work is organized as follows. In Section~\ref{sec:prelim}, we introduce concepts and notation used throughout the paper. In Section~\ref{sec:hardness}, we present the reduction from \GT{} and prove W[1]-hardness, first for the union and then for the symmetric difference, which is the main technical part. We conclude with Section~\ref{sec:concl}.

\section{Preliminaries}\label{sec:prelim}

For a positive integer $m$, let $[m]=\{1,2,\dots,m\}$. Throughout, $P$ is a finite set of $n$ points in the plane with integer weights $\omega\colon P\to\mathbb{Z}$, and $\calA=(A_1,\dots,A_k)$ is a family of boxes. A point belongs to $\triangle\calA$ if and only if it belongs to an odd number of the boxes of $\calA$; we then say that it is \emph{oddly covered} by $\calA$, and \emph{evenly covered} otherwise. In other words, the indicator function of $\triangle\calA$ is the exclusive or (XOR) of the indicator functions of the boxes. We call two boxes \emph{equivalent} if they contain the same points of $P$, and we say that two families of boxes have the same \emph{parity pattern} if they oddly cover the same points of $P$. Replacing boxes by equivalent ones changes neither objective, and $\omega(\triangle\calA)$ depends only on the parity pattern of $\calA$.

A family of $k$ boxes is in \emph{general position} if the $x$-coordinates of the $2k$ vertical sides of its boxes are pairwise distinct and none of them is the $x$-coordinate of a point of $P$, and the same holds for the $y$-coordinates of the $2k$ horizontal sides. Every family of boxes can be brought into general position by replacing each of its boxes with an equivalent box. Indeed, boxes are closed, so moving a side of a box outward does not remove points of $P$ from it, and it does not add points as long as the side is moved by less than the distance to the nearest coordinate of a point of $P$ that differs from the coordinate of the side. Only finitely many amounts are excluded by the conditions of general position, so the sides of all boxes can be moved outward, one after the other, by suitable small amounts.

\paragraph{Parameterized complexity.} A \emph{parameterized problem} is a decision problem whose instances come with a nonnegative integer $k$, the \emph{parameter}. It is \emph{fixed-parameter tractable} (FPT) if it can be solved in $f(k)\cdot |I|^{O(1)}$ time, where $|I|$ is the size of the instance and $f$ is a computable function. The class XP contains all parameterized problems that can be solved in $f(k)\cdot |I|^{g(k)}$ time for computable functions $f$ and $g$; every fixed-parameter tractable problem is in XP. A \emph{parameterized reduction} from a parameterized problem $\Pi_1$ to a parameterized problem $\Pi_2$ is an algorithm that maps an instance of $\Pi_1$ with parameter $k$ to an equivalent instance of $\Pi_2$ with parameter $k'\le g(k)$, in $f(k)\cdot |I|^{O(1)}$ time, for computable functions $f$ and $g$. The class W[1] contains problems, such as \textsc{Clique} parameterized by the size of the clique, that are believed not to be FPT. A problem is W[1]-hard if every problem in W[1] has a parameterized reduction to it; to prove this it suffices to give a parameterized reduction from a known W[1]-hard problem. We refer to~\cite{cygan,downey,flumgrohe} for background.

\paragraph{Grid Tiling.} Our reduction starts from the following problem, in which $(i,j)$ denotes the cell in row~$i$ and column~$j$ of an $r\times r$ grid.

\decisionbox{Grid Tiling}
{Integers $r,q\ge1$ and a nonempty set $S_{i,j}\subseteq[q]\times[q]$ for every $(i,j)\in[r]\times[r]$.}
{$r$.}
{Is it possible to choose a pair $s_{i,j}\in S_{i,j}$ for every cell $(i,j)$ such that the pairs chosen in the same column have the same first coordinate and the pairs chosen in the same row have the same second coordinate?}

\GT{} is W[1]-hard with respect to $r$~\cite{marx07}; see also~\cite[Theorem~14.28]{cygan}. A solution is described by the common first coordinate $a_j$ of each column $j$ and the common second coordinate $b_i$ of each row $i$. Thus an instance is a yes-instance if and only if
\begin{equation}\label{eq:gt}
\text{there are } a_1,\dots,a_r,b_1,\dots,b_r\in[q] \text{ such that } (a_j,b_i)\in S_{i,j} \text{ for all } i,j\in[r].
\end{equation}
We assume that $q$ is at most the total number of pairs listed in the input. This is no restriction: renaming the first coordinates that occur in the input by their ranks, and likewise the second coordinates, preserves~\eqref{eq:gt}.

\section{Parameterized Hardness}\label{sec:hardness}

In this section, we show that \MWU{} and \MWX{} are W[1]-hard when parameterized by $k$. Both results use the same reduction from \GT{}, which we describe in Section~\ref{sec:reduction}. The union is treated in Section~\ref{sec:union}; this case is simpler and prepares the ground for the symmetric difference, which is treated in Section~\ref{sec:xor} and is the main technical part of the paper.

\subsection{The reduction}\label{sec:reduction}

\begin{figure}[t]\centering
\includegraphics[page=2,scale=0.8]{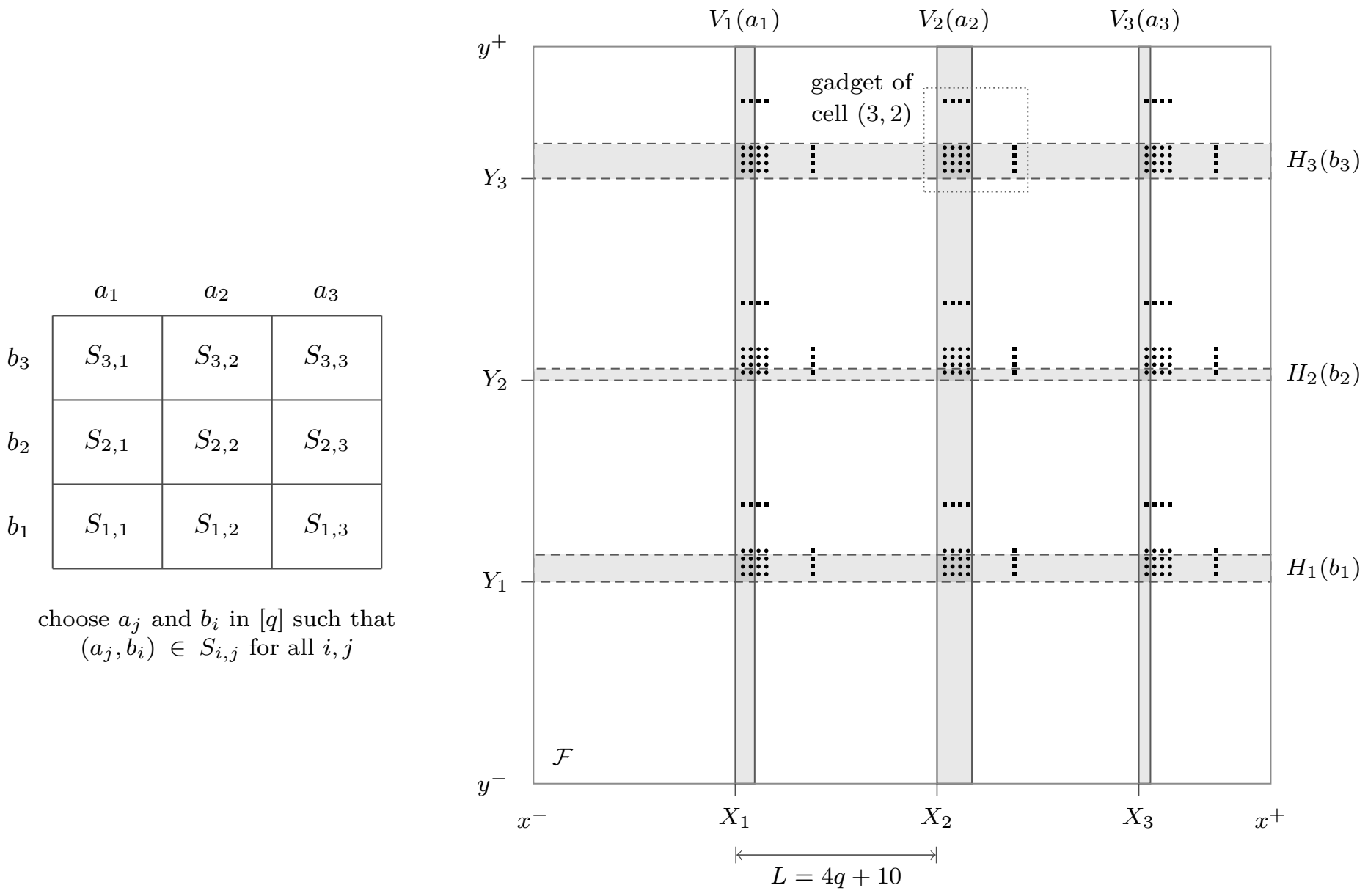}
\caption{The reduction for $r=3$. Left: an instance of \GT. Right: the canonical family $\calC(a,b)$ in the frame $\calF$, to scale for $q=4$; the gadget of cell $(i,j)$ lies where $V_j(a_j)$ and $H_i(b_i)$ cross.}
\label{fig:scheme}
\end{figure}

\begin{figure}[t]\centering
\includegraphics[page=3,scale=1]{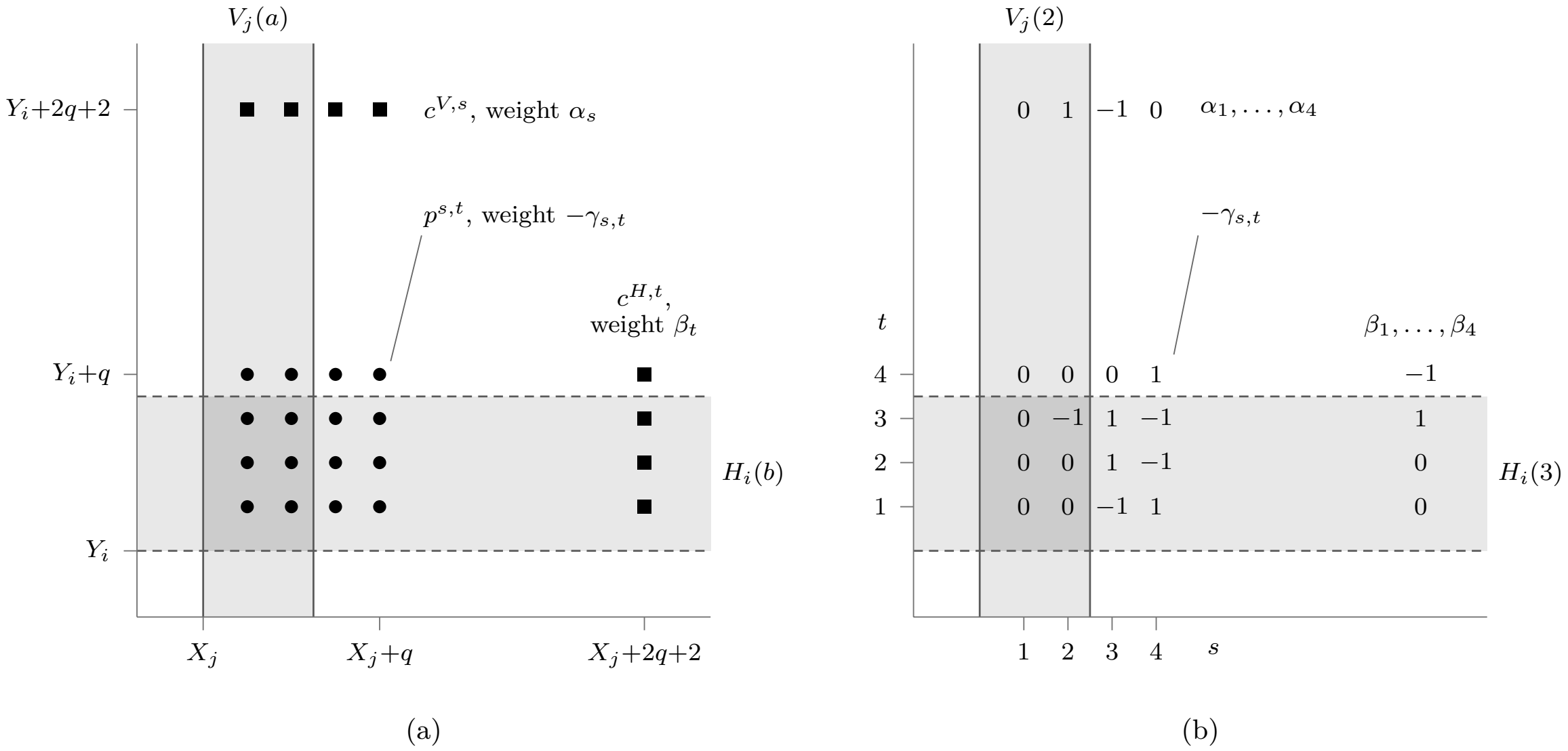}
\caption{The gadget of a cell for $q=4$, with $V_j(2)$ and $H_i(3)$. (a)~Main points (dots) and correction points (squares). (b)~Weights for $S_{i,j}=\{(2,3),(2,4),(3,1),(4,3)\}$: the union of the two boxes has weight $1$ and their symmetric difference weight $2$, since $(2,3)\in S_{i,j}$.}
\label{fig:gadget}
\end{figure}

\begin{figure}[t]\centering
\includegraphics[page=4,scale=0.9]{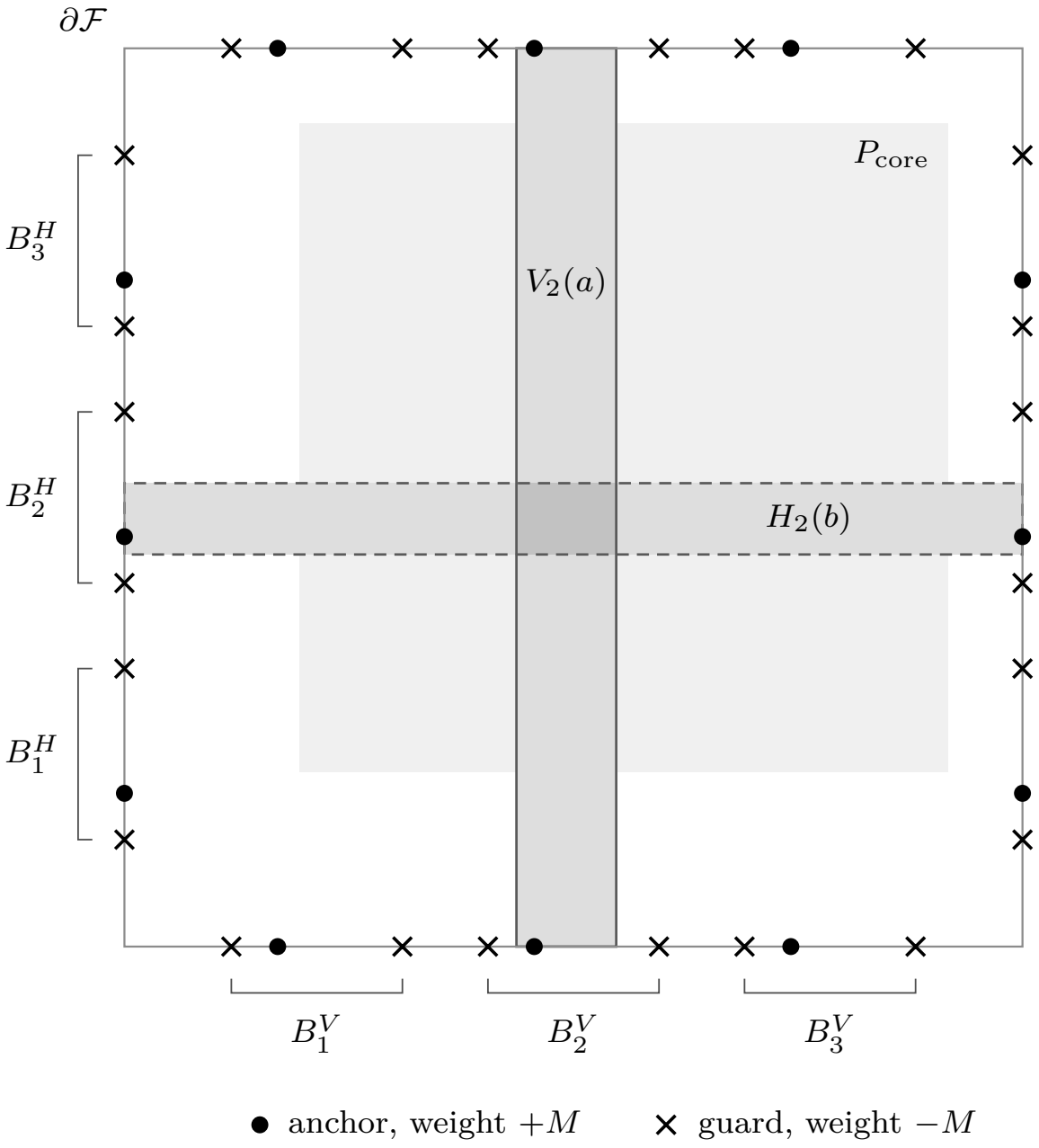}
\caption{The frame for $r=3$ (not to scale), with the corridors $B^V_j$ and $B^H_i$. A canonical box contains the two anchors of its column or row and no guard.}
\label{fig:frame}
\end{figure}

Let $(r,q,(S_{i,j}))$ be an instance of \GT. In this subsection we construct a weighted point set $P$ and two thresholds $\Tu$ and $\Tx$. With $k=2r$, the instance $(P,\omega,k,\Tu)$ of \MWU{} and the instance $(P,\omega,k,\Tx)$ of \MWX{} will both be equivalent to the given instance of \GT. The construction is illustrated in Figures~\ref{fig:scheme}--\ref{fig:frame}.

By~\eqref{eq:gt}, a solution of \GT{} consists of $2r$ numbers, one per column and one per row. We represent each number by one box. The box of column $j$ is a tall box that crosses the whole construction from bottom to top and whose width encodes $a_j$; the box of row $i$ is a wide box that crosses it from left to right and whose height encodes $b_i$. Every column box crosses every row box, and at the crossing of column $j$ and row $i$ we place a gadget that checks whether $(a_j,b_i)\in S_{i,j}$.

 Let $L=4q+10$ and, for $i,j\in[r]$, let $X_j=jL$ and $Y_i=iL$. All points will lie in the frame
\[
\calF=[x^-,x^+]\times[y^-,y^+],\quad\text{where } x^-=y^-=0,\quad x^+=X_r+3q+5,\quad y^+=Y_r+3q+5.
\]

For $i,j\in[r]$ and $a,b\in\{0,1,\dots,q\}$ we define the \emph{canonical boxes}
\[
V_j(a)=[X_j,\,X_j+a+\tfrac12]\times[y^-,y^+]\quad\text{and}\quad H_i(b)=[x^-,x^+]\times[Y_i,\,Y_i+b+\tfrac12],
\]
and for $a=(a_1,\dots,a_r)$ and $b=(b_1,\dots,b_r)$ in $\{0,1,\dots,q\}^r$ the \emph{canonical family}
\[
\calC(a,b)=\bigl(V_1(a_1),\dots,V_r(a_r),H_1(b_1),\dots,H_r(b_r)\bigr).
\]
The value $0$ does not correspond to a value of \GT. We include it because the boxes of an arbitrary solution, once put into canonical form, may turn out to be this thin.

 The gadget of cell $(i,j)$ has to reward the boxes $V_j(a)$ and $H_i(b)$ if and only if $(a,b)\in S_{i,j}$. Since it is analyzed locally, we fix a cell $(i,j)$ for the rest of this paragraph and omit the indices $i,j$ from the names of the objects attached to it. For $a,b\in\{0,1,\dots,q\}$ let $F(a,b)=1$ if $(a,b)\in S_{i,j}$ and $F(a,b)=0$ otherwise; in particular $F(a,b)=0$ if $a=0$ or $b=0$. For $s,t\in[q]$ consider the \emph{mixed differences}
\begin{equation}\label{eq:gamma}
\gamma_{s,t}=F(s,t)-F(s-1,t)-F(s,t-1)+F(s-1,t-1)\in\{-2,-1,0,1,2\}.
\end{equation}
They recover $F$ by summation: for all $a,b\in\{0,1,\dots,q\}$,
\begin{equation}\label{eq:sum}
F(a,b)=\sum_{s=1}^{a}\sum_{t=1}^{b}\gamma_{s,t},
\end{equation}
because the double sum telescopes and $F$ vanishes when one of its arguments is $0$. This telescoping of mixed differences is the same device that Backurs, Dikkala, and Tzamos~\cite[Section~4.2]{backurs} use for the maximum subarray problem; the new ingredient here is the correction points below, which are needed because the cell is crossed by two different boxes. For instance, if $q=2$ and $S_{i,j}=\{(1,1)\}$, then $\gamma_{1,1}=\gamma_{2,2}=1$ and $\gamma_{1,2}=\gamma_{2,1}=-1$. The gadget consists of the following $q^2+2q$ points (see Figure~\ref{fig:gadget}(a)):
\begin{itemize}
\item the \emph{main points} $p^{s,t}=(X_j+s,\,Y_i+t)$ of weight $-\gamma_{s,t}$, for $s,t\in[q]$;
\item the \emph{vertical correction points} $c^{V,s}=(X_j+s,\,Y_i+2q+2)$ of weight $\alpha_s=\sum_{t=1}^{q}\gamma_{s,t}$, for $s\in[q]$;
\item the \emph{horizontal correction points} $c^{H,t}=(X_j+2q+2,\,Y_i+t)$ of weight $\beta_t=\sum_{s=1}^{q}\gamma_{s,t}$, for $t\in[q]$.
\end{itemize}
By~\eqref{eq:sum}, $\alpha_s=F(s,q)-F(s-1,q)$ and $\beta_t=F(q,t)-F(q,t-1)$, so the correction weights lie in $\{-1,0,1\}$. Points of weight zero are kept, so that the point set does not depend on the sets $S_{i,j}$.

The idea of the gadget is the following. The main point $p^{s,t}$ lies in $V_j(a)$ exactly when $s\le a$, and in $H_i(b)$ exactly when $t\le b$. Writing $u_s$ and $v_t$ for the indicators of these two events, the point lies in the union of the two boxes with indicator $u_s+v_t-u_sv_t$, and it is oddly covered by them with indicator $u_s+v_t-2u_sv_t$. Summed over the gadget with the weights $-\gamma_{s,t}$, the products $u_sv_t$ yield $F(a,b)$ by~\eqref{eq:sum}, and the correction points are there to cancel the terms that are linear in $u_s$ and in $v_t$. Figure~\ref{fig:gadget}(b) shows a numerical example, and Lemma~\ref{lem:canonical} below makes the computation precise.

Let $\Pcore$ be the set of all main and correction points of all cells, and let
\[
\Wcore=\sum_{p\in\Pcore}|\omega(p)|\qquad\text{and}\qquad M=\Wcore+1.
\]
On the boundary of $\calF$ we place $4r$ \emph{anchors} of weight $+M$ and $8r$ \emph{guards} of weight $-M$ (see Figure~\ref{fig:frame}):
\begin{itemize}
\item for every column $j$, the anchors $(X_j+\frac14,\,y^-)$ and $(X_j+\frac14,\,y^+)$ and the guards $(X_j-1,\,y^\pm)$ and $(X_j+q+1,\,y^\pm)$, on the bottom and top sides of $\calF$;
\item for every row $i$, the anchors $(x^-,\,Y_i+\frac14)$ and $(x^+,\,Y_i+\frac14)$ and the guards $(x^\pm,\,Y_i-1)$ and $(x^\pm,\,Y_i+q+1)$, on the left and right sides of $\calF$.
\end{itemize}
The open interval $B^V_j=(X_j-1,\,X_j+q+1)$ is the \emph{corridor} of column $j$, and $B^H_i=(Y_i-1,\,Y_i+q+1)$ is the corridor of row $i$. On its side of $\calF$, each anchor lies between the two guards of its column or row. Since $L>q+2$, corridors of different columns are disjoint, and so are corridors of different rows; moreover $x^-<X_1-1$ and $X_r+q+1<x^+$, and similarly for the rows. Consequently, when the boundary of $\calF$ is traversed, any two consecutive anchors are separated by at least one guard.

 The point set $P$ consists of $\Pcore$, the anchors, and the guards. We set
\[
k=2r,\qquad \Tu=4rM+r^2,\qquad \Tx=4rM+2r^2.
\]
The construction has $n=r^2(q^2+2q)+12r$ points and can be carried out in polynomial time. All coordinates are multiples of $\frac14$ between $0$ and $x^+=y^+=O(rq)$; multiplying them by $4$ changes no incidence and makes them integers of absolute value $O(n)$. The weights of the points of $\Pcore$ have absolute value at most $2$, hence $M\le 2n+1$, and all weights are integers of absolute value at most $2n+1$.

The next lemma describes how canonical families interact with the construction. It is the only place where the weights of the gadgets are used.

\begin{lemma}\label{lem:canonical}
Let $a,b\in\{0,1,\dots,q\}^r$ and let $\calC=\calC(a,b)$.
\begin{enumerate}
\item[(i)] Every anchor lies in exactly one box of $\calC$, and no guard lies in a box of $\calC$.
\item[(ii)] For every cell $(i,j)$, the points of its gadget contribute $F_{i,j}(a_j,b_i)$ to $\omega(\bigcup\calC)$ and $2F_{i,j}(a_j,b_i)$ to $\omega(\triangle\calC)$. Consequently,
\end{enumerate}

\[
\omega\Bigl(\bigcup\calC\Bigr)=4rM+\sum_{i,j\in[r]}F_{i,j}(a_j,b_i)\qquad\text{and}\qquad \omega(\triangle\calC)=4rM+2\sum_{i,j\in[r]}F_{i,j}(a_j,b_i).
\]
\end{lemma}

\begin{proof}
We first determine the points contained in a canonical box. The $x$-coordinates of the points of $P$ are $x^-$, $x^+$ and, for every column $j$, the numbers $X_j-1$, $X_j+\frac14$, $X_j+1,\dots,X_j+q$, $X_j+q+1$, and $X_j+2q+2$. Those of column $j$ lie in $[X_j-1,\,X_j+2q+2]$, and since $L=4q+10$ this interval is disjoint from the $x$-range $[X_{j'},\,X_{j'}+a+\frac12]$ of $V_{j'}(a)$ for every $j'\neq j$; the same holds for $x^-$ and $x^+$. Among the coordinates of column $j$, the $x$-range of $V_j(a)$ contains exactly $X_j+\frac14$ and $X_j+1,\dots,X_j+a$. As $V_j(a)$ spans $\calF$ vertically, we conclude:
\begin{equation}\label{eq:incidence}
\parbox{0.86\linewidth}{$V_j(a)$ contains the two anchors of column $j$ and, for every row $i$ and every $s\le a$, the points $p^{s,t}$ $(t\in[q])$ and $c^{V,s}$ of cell $(i,j)$; it contains no other point of $P$.}
\end{equation}
The symmetric statement holds for $H_i(b)$. In particular, (i) holds.

For (ii), fix a cell $(i,j)$, and let $u_s=\1[s\le a_j]$ and $v_t=\1[t\le b_i]$. By~\eqref{eq:incidence}, among the boxes of $\calC$ the point $p^{s,t}$ lies in $V_j(a_j)$ if and only if $u_s=1$, in $H_i(b_i)$ if and only if $v_t=1$, and in no other box; the point $c^{V,s}$ lies only in $V_j(a_j)$, and it does so if and only if $u_s=1$; and the point $c^{H,t}$ lies only in $H_i(b_i)$, and it does so if and only if $v_t=1$. Hence the contribution of the gadget to $\omega(\bigcup\calC)$ is
\[
-\sum_{s,t}\gamma_{s,t}\,(u_s+v_t-u_sv_t)+\sum_s\alpha_su_s+\sum_t\beta_tv_t=\sum_{s,t}\gamma_{s,t}\,u_sv_t=F_{i,j}(a_j,b_i),
\]
where the first equality uses the definitions of $\alpha_s$ and $\beta_t$, and the second one is~\eqref{eq:sum}. For $\omega(\triangle\calC)$ the term $u_s+v_t-u_sv_t$ is replaced by $u_s+v_t-2u_sv_t$, and the same computation gives $2F_{i,j}(a_j,b_i)$.

Finally, by (i) every anchor is contained in $\bigcup\calC$ and in $\triangle\calC$, and no guard is. The anchors therefore contribute $4rM$ to both objectives, and the two formulas follow from (ii).
\end{proof}

Lemma~\ref{lem:canonical} already yields one direction of both reductions: if $a$ and $b$ satisfy~\eqref{eq:gt}, then $\omega(\bigcup\calC(a,b))=\Tu$ and $\omega(\triangle\calC(a,b))=\Tx$. For the converse we have to show that a family of $2r$ arbitrary boxes that reaches the threshold behaves like a canonical family. This is done in the next two subsections.

\subsection{The union of \texorpdfstring{$k$}{k} boxes}\label{sec:union}

For the union, the anchors and guards force every single box of a good solution to be equivalent to a canonical box.

\begin{lemma}\label{lem:union}
Let $\calA$ be a family of $2r$ boxes with $\omega(\bigcup\calA)\ge\Tu$. Then there are $a,b\in\{0,1,\dots,q\}^r$ such that the boxes of $\calA$ can be ordered so that they are equivalent, one by one, to the boxes of $\calC(a,b)$.
\end{lemma}

\begin{proof}
The points of $\Pcore$ contribute at most $\Wcore<M$ in absolute value. If some anchor were not covered, or some guard were covered, we would have $\omega(\bigcup\calA)\le(4r-1)M+\Wcore<4rM\le\Tu$. Hence the boxes of $\calA$ cover all anchors and contain no guard.

We claim that a box $A$ that contains no guard contains at most two anchors, and that if it contains two, they are the two anchors of one column or the two anchors of one row. Recall that with any two points, $A$ contains the axis-parallel rectangle spanned by them. First, $A$ cannot contain two anchors on the same side of $\calF$, because the segment between them contains a guard. Second, $A$ cannot contain anchors on two adjacent sides of $\calF$: it would contain the common corner of these sides, and the part of either side between the corner and the anchor contains a guard. Third, if $A$ contains the bottom anchor of a column $j$ and the top anchor of a column $j'$, then it also contains the bottom anchor of column $j'$, so $j'=j$ by the first case; the same holds for left and right anchors. Thus any two anchors in $A$ belong to the same column or to the same row, and $A$ cannot contain three anchors.

There are $4r$ anchors and $2r$ boxes. Therefore every box of $\calA$ contains exactly two anchors, those of a column or of a row, and each column and each row is served by exactly one box.

Let $A=[x_1,x_2]\times[y_1,y_2]$ be the box that contains the two anchors of column $j$. Then $[y_1,y_2]\supseteq[y^-,y^+]$ and $x_1\le X_j+\frac14\le x_2$. Since $A$ contains neither of the guards $(X_j-1,y^-)$ and $(X_j+q+1,y^-)$, we get $X_j-1<x_1$ and $x_2<X_j+q+1$. As all points of $P$ lie in $\calF$, the box $A$ contains exactly the points of $P$ whose $x$-coordinate lies in $[x_1,x_2]$. The only such coordinates in the corridor $B^V_j$ are $X_j+\frac14$ and $X_j+1,\dots,X_j+q$, and $[x_1,x_2]$ contains the first of them. Hence it contains $X_j+\frac14$ and $X_j+1,\dots,X_j+a_j$ for some $a_j\in\{0,1,\dots,q\}$, and no other, so $A$ is equivalent to $V_j(a_j)$ by~\eqref{eq:incidence}. By symmetry, the box that contains the two anchors of row $i$ is equivalent to $H_i(b_i)$ for some $b_i\in\{0,1,\dots,q\}$.
\end{proof}

We can now prove the hardness of the union.

\begin{theorem}\label{thm:union}
\MWU{} is W[1]-hard when parameterized by $k$, even when all coordinates and all weights are integers of absolute value $O(n)$, where $n$ is the number of points.
\end{theorem}

\begin{proof}
We give a parameterized reduction from \GT{}, using the construction of Section~\ref{sec:reduction} with $k=2r$ and threshold $\Tu$. We show that the given instance of \GT{} is a yes-instance if and only if there is a family $\calA$ of $k=2r$ boxes with $\omega(\bigcup\calA)\ge\Tu$. If $a$ and $b$ satisfy~\eqref{eq:gt}, then $\omega(\bigcup\calC(a,b))=4rM+r^2=\Tu$ by Lemma~\ref{lem:canonical}. Conversely, let $\omega(\bigcup\calA)\ge\Tu$, and let $a$ and $b$ be given by Lemma~\ref{lem:union}. Since equivalent boxes contain the same points of $P$, Lemma~\ref{lem:canonical} gives
\[
4rM+r^2\le\omega\Bigl(\bigcup\calA\Bigr)=\omega\Bigl(\bigcup\calC(a,b)\Bigr)=4rM+\sum_{i,j\in[r]}F_{i,j}(a_j,b_i).
\]
The sum has $r^2$ terms in $\{0,1\}$, so all of them are equal to $1$. Hence $a_j,b_i\in[q]$ and $(a_j,b_i)\in S_{i,j}$ for all $i,j$, which is~\eqref{eq:gt}.

The construction takes polynomial time and the new parameter is $k=2r$, so this is a parameterized reduction from \GT. The coordinates and weights are bounded as shown in Section~\ref{sec:reduction}.
\end{proof}

\subsection{The symmetric difference of \texorpdfstring{$k$}{k} boxes}\label{sec:xor}

\begin{figure}[t]\centering
\includegraphics[page=7,scale=1.1]{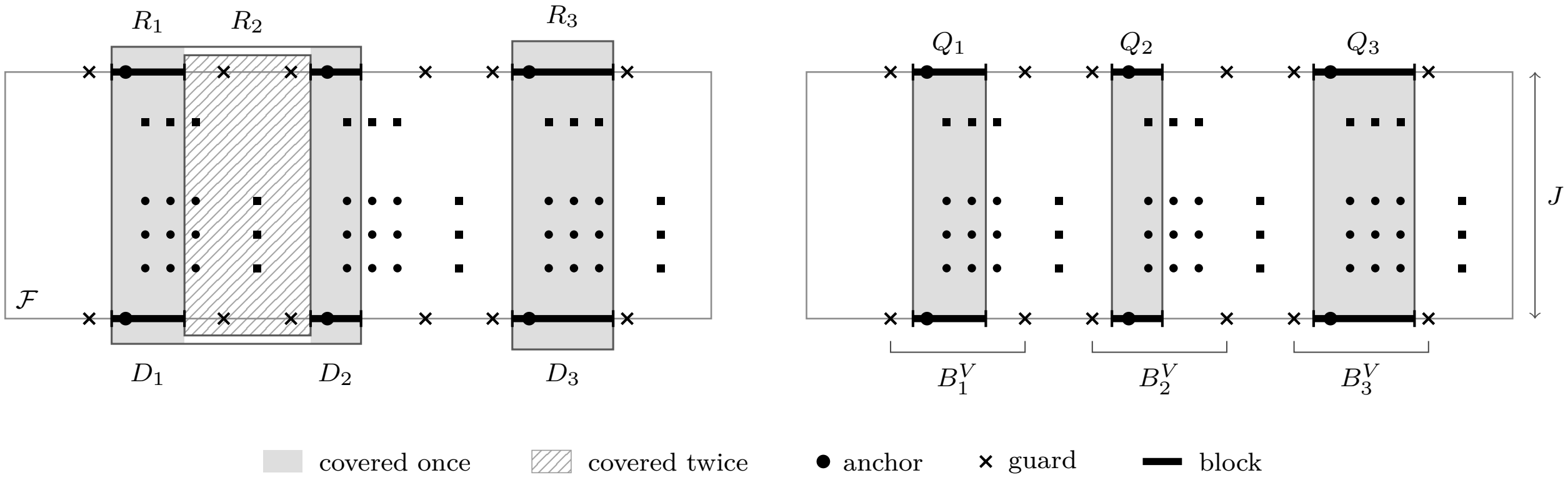}\caption{Step~4 for $r=3$ and $q=3$, vertical boxes only. Left: $R_1$ and $R_2$ both contain the four guards between the anchors of columns~1 and~2. Right: the disjoint boxes $Q_j=D_j\times J$ have the same parity pattern and are equivalent to $V_1(2),V_2(1),V_3(3)$.}
\label{fig:exchange}
\end{figure}

We now turn to the symmetric difference, for which we use the same point set and the threshold $\Tx$. Lemma~\ref{lem:canonical} again provides one direction. For the other direction, the proof of Lemma~\ref{lem:union} breaks down at its very first step. If $\omega(\triangle\calA)\ge\Tx$, we can only conclude that every anchor is oddly covered and that every guard is evenly covered. A box may thus contain guards, as long as other boxes contain them as well, and the statement of Lemma~\ref{lem:union} is in fact false for the symmetric difference. For example, let $U_1=[X_j,\,X_{j+1}+a'+\frac12]\times[y^-,y^+]$ be the smallest box that contains the canonical boxes $V_j(a)$ and $V_{j+1}(a')$, and let $U_2=[X_j+a+\frac34,\,X_{j+1}-\frac12]\times[y^-,y^+]$ cover the part of $U_1$ between them. The two boxes $U_1$ and $U_2$ oddly cover the same points of $P$ as $V_j(a)$ and $V_{j+1}(a')$, so they can replace them in any canonical family without changing its weight. Yet both contain guards, and neither is equivalent to a canonical box (Figure~\ref{fig:exchange}, left, shows a family of this kind).

What survives is a statement about the family as a whole.

\begin{lemma}\label{lem:xor}
Let $\calA$ be a family of $2r$ boxes with $\omega(\triangle\calA)\ge\Tx$. Then there are $a,b\in\{0,1,\dots,q\}^r$ such that $\calA$ and $\calC(a,b)$ have the same parity pattern.
\end{lemma}

The rest of this subsection is devoted to the proof of Lemma~\ref{lem:xor}, from which the theorem follows as for the union. The proof studies how the boxes meet the boundary $\partial\calF$ of the frame. Since the anchors lie on the four sides of $\calF$, in a family in general position (Section~\ref{sec:prelim}) no side of a box lies on a line that supports a side of $\calF$.

\begin{figure}[t]\centering
\includegraphics[page=5,scale=1.1]{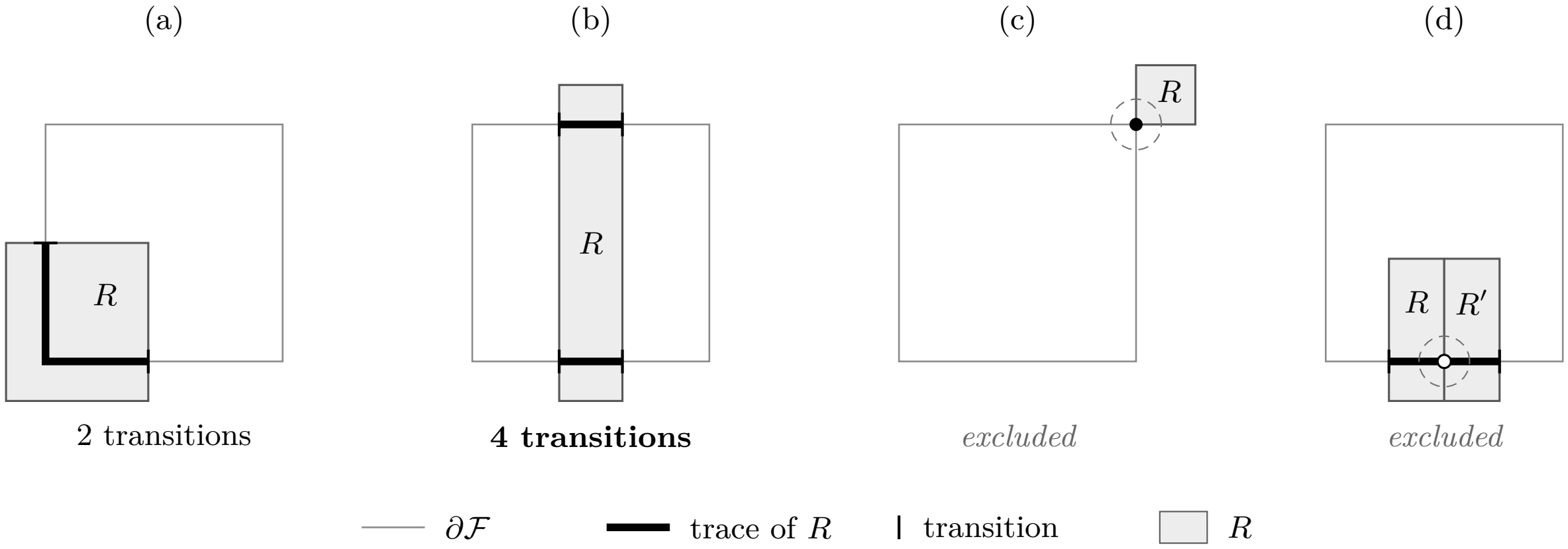}
\caption{Traces of a box $R$ on $\partial\calF$ (thick) and their transitions. Only a box crossing two opposite sides (b) has four transitions; general position excludes (c) and (d).}
\label{fig:traces}
\end{figure}

 Let $R$ be a box of a family in general position. The \emph{trace} of $R$ is the set $R\cap\partial\calF$. A \emph{transition} of $R$ is a point $z$ of $\partial\calF$ such that every neighborhood of $z$ contains points of $\partial\calF$ in $R$ and points of $\partial\calF$ not in $R$. Figure~\ref{fig:traces} shows the possible traces.

\begin{lemma}\label{lem:traces}
Let $R=[x_1,x_2]\times[y_1,y_2]$ be a box of a family in general position.
\begin{enumerate}
\item[(a)] The trace of $R$ is empty, or it is all of $\partial\calF$, or it consists of one or two arcs of positive length. The transitions of $R$ are the endpoints of these arcs. Each of them lies in the relative interior of a side of $\calF$ and is one of the points $(x_1,y^\pm)$, $(x_2,y^\pm)$, $(x^\pm,y_1)$, $(x^\pm,y_2)$.
\item[(b)] $R$ has at most four transitions. It has exactly four if and only if it meets two opposite sides of $\calF$ and is disjoint from the other two sides. If these are the bottom and top sides, then $x^-<x_1<x_2<x^+$ and $y_1<y^-<y^+<y_2$.
\end{enumerate}
\end{lemma}

\begin{proof}
By general position, $x_1,x_2\notin\{x^-,x^+\}$ and $y_1,y_2\notin\{y^-,y^+\}$. The box $R$ meets the bottom side of $\calF$ if and only if $y_1<y^-<y_2$ and the intervals $[x_1,x_2]$ and $[x^-,x^+]$ intersect, and in this case
\[
R\cap\bigl([x^-,x^+]\times\{y^-\}\bigr)=[\max(x_1,x^-),\,\min(x_2,x^+)]\times\{y^-\}
\]
is a segment of positive length. Each endpoint of this segment is either a corner of $\calF$ that lies in the interior of $R$, or one of the points $(x_1,y^-)$, $(x_2,y^-)$ in the relative interior of the side. The same holds for the other three sides. If $R$ meets two adjacent sides of $\calF$, the conditions above show that their common corner lies in the interior of $R$, so the two segments belong to the same arc of the trace and the corner is not a transition. Hence, if $R$ meets all four sides, its trace is $\partial\calF$; otherwise the trace has one arc for every maximal group of consecutive sides of $\calF$ met by $R$. There are two such groups if $R$ meets exactly two opposite sides, and at most one in all other cases. The transitions are the endpoints of the arcs, two per arc, which proves (a) and the first two statements of (b).

Finally, suppose that $R$ meets the bottom and top sides and is disjoint from the left and right sides. Then $y_1<y^-$ and $y^+<y_2$. Since $R$ does not meet the left side while $[y_1,y_2]$ and $[y^-,y^+]$ intersect, we do not have $x_1<x^-<x_2$; as $x_2>x^-$, this gives $x_1>x^-$. In the same way $x_2<x^+$.
\end{proof}

We can now prove the canonical form. The proof has four steps, illustrated in Figures~\ref{fig:counting} and~\ref{fig:exchange}.

\begin{proof}[Proof of Lemma~\ref{lem:xor}]
Let $\calA$ be a family of $k=2r$ boxes with $\omega(\triangle\calA)\ge\Tx$.

\noindent\textbf{Step 1:} The points of $\Pcore$ contribute at most $\Wcore<M$ in absolute value. If some anchor were evenly covered, or some guard were oddly covered, we would have $\omega(\triangle\calA)\le(4r-1)M+\Wcore<4rM<\Tx$. Hence every anchor is oddly covered and every guard is evenly covered by $\calA$. As explained in Section~\ref{sec:prelim}, we may assume that $\calA$ is in general position; this changes neither the parity pattern of $\calA$ nor the conclusion of the lemma.

\noindent\textbf{Step 2:} Let $Z$ be the set of all transitions of all boxes of $\calA$. By Lemma~\ref{lem:traces}(a) and general position, transitions of different boxes are different points, and no transition is an anchor, a guard, or a corner of $\calF$. Therefore
\begin{equation}\label{eq:Zupper}
|Z|\le4k=8r
\end{equation}
by Lemma~\ref{lem:traces}(b). The set $Z$ is not empty: otherwise the trace of every box would be empty or all of $\partial\calF$, and all points of $\partial\calF$ would be covered with the same parity, whereas the anchors are oddly covered and the guards are evenly covered.

The points of $Z$ cut $\partial\calF$ into $|Z|$ open arcs. On each of these arcs no box has a transition, so either all points of the arc are oddly covered or all are evenly covered; in the first case we call the arc a \emph{block}. At a point of $Z$ exactly one box has a transition, so one of the two arcs that end there is a block and the other is not. Hence blocks and non-blocks alternate along $\partial\calF$, and there are exactly $|Z|/2$ blocks.
\begin{figure}[t]\centering
\includegraphics[page=6,scale=0.9]{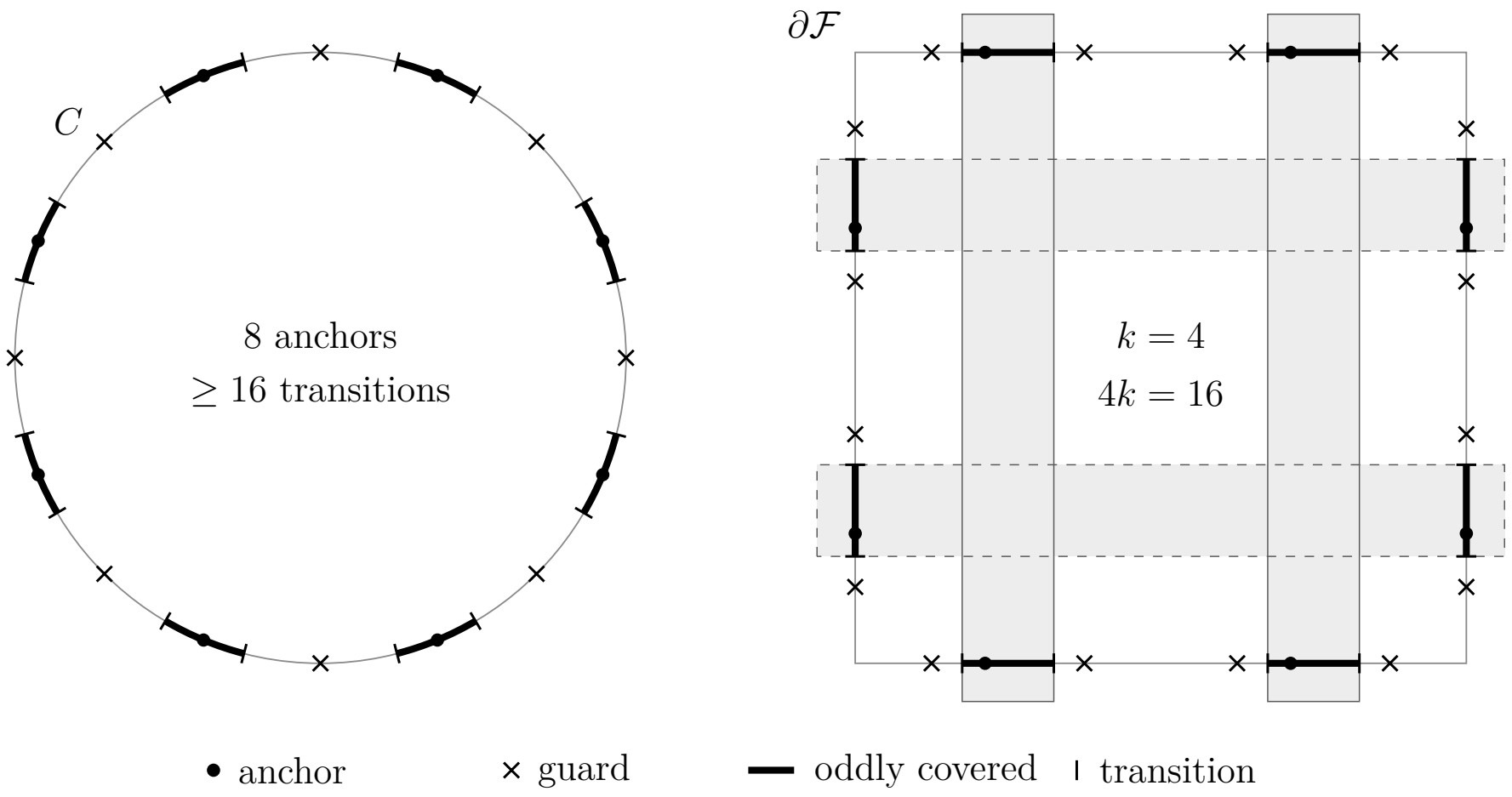}
\caption{Step~2 for $r=2$: eight anchors separated by guards force at least $16$ transitions, and $k=4$ boxes have at most $16$.}
\label{fig:counting}
\end{figure}
Every anchor lies in a block. No block contains two anchors: by the construction of the frame, an arc of $\partial\calF$ that contains two anchors also contains a guard, and guards are evenly covered. Hence there are at least $4r$ blocks, that is, $|Z|\ge8r$. Together with~\eqref{eq:Zupper} we obtain $|Z|=8r$: there are exactly $4r$ blocks, one around each anchor and each lying between the two guards next to its anchor, and every box of $\calA$ has exactly four transitions. By Lemma~\ref{lem:traces}(b), every box of $\calA$ meets two opposite sides of $\calF$ and is disjoint from the other two. We call it \emph{vertical} if it meets the bottom and top sides, and \emph{horizontal} otherwise (see Figure~\ref{fig:counting}, right).

\noindent\textbf{Step 3:} Let $n_V$ and $n_H$ be the numbers of vertical and of horizontal boxes, so $n_V+n_H=2r$. Consider the bottom side of $\calF$. Horizontal boxes are disjoint from it, and by Lemma~\ref{lem:traces} a vertical box $[x_1,x_2]\times[y_1,y_2]$ has exactly two transitions on it, namely $(x_1,y^-)$ and $(x_2,y^-)$. So the bottom side contains exactly $2n_V$ points of $Z$. On the other hand, the block around the bottom anchor of column $j$ contains neither of the two guards $(X_j-1,y^-)$ and $(X_j+q+1,y^-)$, so it lies between them, and its two endpoints are points of $Z$ on the bottom side. Different blocks have different endpoints, so the bottom side contains at least $2r$ points of $Z$. Hence $n_V\ge r$, and by the same argument on the left side $n_H\ge r$. Therefore $n_V=n_H=r$.

In particular, the bottom side contains exactly $2r$ points of $Z$, the endpoints of the blocks around its $r$ anchors, and no other block meets the bottom side. Let $D_j$ be the open interval of the $x$-coordinates of the block around the bottom anchor of column $j$. Then
\begin{equation}\label{eq:Dj}
X_j+\tfrac14\in D_j\subseteq B^V_j\qquad\text{for every } j\in[r],
\end{equation}
and a point $(x,y^-)$ of the bottom side that is not in $Z$ is oddly covered by $\calA$ if and only if $x\in D_1\cup\dots\cup D_r$.

\noindent\textbf{Step 4:} Let $R_\ell=I_\ell\times J_\ell$, for $\ell\in[r]$, be the vertical boxes. By Lemma~\ref{lem:traces}(b), $I_\ell\subset(x^-,x^+)$ and $J_\ell\supset J$, where $J=[y^-,y^+]$. Since all points of $P$ lie in $\calF$, a point $(x,y)$ of $P$ lies in $R_\ell$ if and only if $x\in I_\ell$; in other words, $R_\ell$ is equivalent to $I_\ell\times J$. For a real number $x$ let $\delta_V(x)\in\{0,1\}$ be the parity of the number of indices $\ell$ with $x\in I_\ell$. Then a point $(x,y)$ of $P$ is oddly covered by the vertical boxes if and only if $\delta_V(x)=1$.

We determine $\delta_V$ from the bottom side of $\calF$. Let $x^-<x<x^+$. The point $(x,y^-)$ lies in $R_\ell$ if and only if $x\in I_\ell$, and it lies in no horizontal box. Thus $\delta_V(x)=1$ if and only if $(x,y^-)$ is oddly covered by $\calA$. Now let $x$ be the $x$-coordinate of a point of $P$. If $x\in\{x^-,x^+\}$, then $\delta_V(x)=0$. Otherwise $(x,y^-)$ is not in $Z$, by general position, and Step~3 shows that $\delta_V(x)=1$ if and only if $x\in D_1\cup\dots\cup D_r$. Hence the vertical boxes oddly cover the same points of $P$ as the pairwise disjoint boxes $Q_j=D_j\times J$, $j\in[r]$, with $D_j$ replaced by its closure (see Figure~\ref{fig:exchange}).

It remains to round the boxes $Q_j$. The only $x$-coordinates of points of $P$ in the corridor $B^V_j$ are $X_j+\frac14$ and $X_j+1,\dots,X_j+q$. By~\eqref{eq:Dj}, $D_j$ is an interval inside this corridor that contains $X_j+\frac14$. So there is $a_j\in\{0,1,\dots,q\}$ such that $D_j$ contains $X_j+\frac14$ and $X_j+1,\dots,X_j+a_j$, and no other $x$-coordinate of a point of $P$. By~\eqref{eq:incidence}, $Q_j$ is equivalent to $V_j(a_j)$ (see Figure~\ref{fig:exchange}, right). Consequently, the vertical boxes of $\calA$ have the same parity pattern as $(V_1(a_1),\dots,V_r(a_r))$.

By symmetry, there is $b\in\{0,1,\dots,q\}^r$ such that the horizontal boxes of $\calA$ have the same parity pattern as $(H_1(b_1),\dots,H_r(b_r))$. A point is oddly covered by $\calA$ if and only if it is oddly covered by exactly one of the two groups of boxes. Therefore $\calA$ and $\calC(a,b)$ have the same parity pattern.
\end{proof}

Note that the exchange in Step~4 does not preserve the incidences of the individual boxes, and in view of the example at the beginning of this section it cannot. It only preserves the parity pattern of the vertical boxes taken together, which is all that the objective depends on.

We can now prove the hardness of the symmetric difference.

\begin{theorem}\label{thm:xor}
\MWX{} is W[1]-hard when parameterized by $k$, even when all coordinates and all weights are integers of absolute value $O(n)$, where $n$ is the number of points.
\end{theorem}

\begin{proof}
We use the same construction, now with threshold $\Tx$. We show that the given instance of \GT{} is a yes-instance if and only if there is a family $\calA$ of $k=2r$ boxes with $\omega(\triangle\calA)\ge\Tx$. If $a$ and $b$ satisfy~\eqref{eq:gt}, then $\omega(\triangle\calC(a,b))=4rM+2r^2=\Tx$ by Lemma~\ref{lem:canonical}. Conversely, let $\omega(\triangle\calA)\ge\Tx$, and let $a$ and $b$ be given by Lemma~\ref{lem:xor}. Since $\omega(\triangle\calA)$ depends only on the parity pattern of $\calA$, Lemma~\ref{lem:canonical} gives
\[
4rM+2r^2\le\omega(\triangle\calA)=\omega(\triangle\calC(a,b))=4rM+2\sum_{i,j\in[r]}F_{i,j}(a_j,b_i).
\]
As before, all $r^2$ terms of the sum are equal to $1$, so $a_j,b_i\in[q]$ and $(a_j,b_i)\in S_{i,j}$ for all $i,j$, which is~\eqref{eq:gt}. The remaining properties of the reduction are as in the proof of Theorem~\ref{thm:union}.
\end{proof}

\paragraph{A lower bound under ETH.} Since $k=2r$, both $n$ and the input size $|I|$ are polynomially bounded in $rq$, and renaming the coordinates by their ranks does not increase $q$, an $f(k)n^{o(k)}$-time or $f(k)|I|^{o(k)}$-time algorithm for either problem would yield an $f'(r)q^{o(r)}$-time algorithm for \GT, contradicting the Exponential Time Hypothesis (ETH)~\cite[Theorem~14.28]{cygan}. Thus, under ETH, the exponent $2k$ in the known upper bound~\cite{weighted} cannot be reduced to $o(k)$.

\section{Conclusion}\label{sec:concl}

In this work, we showed that selecting $k$ boxes of maximum weight is W[1]-hard with respect to $k$ both for the symmetric difference and for the union, which settles the question left open in~\cite{weighted}. The hardness holds already when all coordinates and weights are integers of absolute value $O(n)$, so it does not come from large numbers, and our reduction also shows that, under ETH, no algorithm runs in $f(k)n^{o(k)}$ time. The plane is the first dimension in which this happens: on a line, the symmetric difference of $k$ intervals is a union of at most $k$ disjoint intervals, and every such union is the symmetric difference of $k$ intervals, so both problems reduce to selecting at most $k$ disjoint intervals of maximum total weight, which is solvable in polynomial time by dynamic programming.

The proof for the union follows the usual pattern of reductions from \GT{}, in which heavy points confine every object of a solution. The proof for the symmetric difference cannot rely on this, since a heavy negative point covered twice costs nothing. It rests instead on a counting argument that is not specific to boxes: if every object of a solution can change the parity pattern along a closed curve at most $\tau$ times, and anchors separated by guards force $\tau k$ changes, then each of the $k$ objects must use all its $\tau$ changes, and the solution can then be exchanged for a canonical one as a whole. We expect this argument to be useful for other problems in which covering a point twice cancels its contribution, such as selection problems for other shapes, or for other objectives defined by the parity of the coverage.

\section*{Statements and Declarations}

\paragraph{Funding.} Luis H. Herrera is partially supported by the Initiation in Research Projects Competition, year 2026, code PII26-02, Universidad Tecnol\'ogica Metropolitana, Chile. Pablo P\'erez-Lantero is partially supported by project DICYT 042632PL\_REG, Vicerrector\'ia de Investigaci\'on, Desarrollo e Innovaci\'on, USACH, Chile.

\paragraph{Competing interests.} The authors have no relevant financial or non-financial interests to disclose.

\paragraph{Data availability.} Data sharing is not applicable to this article, as no datasets were generated or analysed.

\bibliographystyle{abbrv}
\bibliography{reference}

\begin{thebibliography}{10}

\bibitem{agarwal}
D.~Agarwal, J.~M. Phillips, and S.~Venkatasubramanian.
\newblock The hunting of the bump: On maximizing statistical discrepancy.
\newblock In {\em Proceedings of the Seventeenth Annual ACM-SIAM Symposium on
  Discrete Algorithms (SODA 2006)}, pages 1137--1146. ACM Press, 2006.

\bibitem{arkin}
E.~M. Arkin, G.~Barequet, and J.~S.~B. Mitchell.
\newblock Algorithms for two-box covering.
\newblock In {\em Proceedings of the Twenty-Second Annual Symposium on
  Computational Geometry (SoCG 2006)}, pages 459--467. Association for
  Computing Machinery, 2006.

\bibitem{backurs}
A.~Backurs, N.~Dikkala, and C.~Tzamos.
\newblock Tight hardness results for maximum weight rectangles.
\newblock In {\em 43rd International Colloquium on Automata, Languages, and
  Programming (ICALP 2016)}, volume~55 of {\em Leibniz International
  Proceedings in Informatics (LIPIcs)}, pages 81:1--81:13, 2016.

\bibitem{barbay}
J.~Barbay, T.~M. Chan, G.~Navarro, and P.~P{\'e}rez-Lantero.
\newblock Maximum-weight planar boxes in {$O(n^2)$} time (and better).
\newblock {\em Information Processing Letters}, 114(8):437--445, 2014.

\bibitem{bereg}
S.~Bereg, S.~Cabello, J.~M. D{\'i}az-B{\'a}{\~n}ez, P.~P{\'e}rez-Lantero,
  C.~Seara, and I.~Ventura.
\newblock The class cover problem with boxes.
\newblock {\em Computational Geometry}, 45(7):294--304, 2012.

\bibitem{bonnet}
{\'E}.~Bonnet, P.~Giannopoulos, and M.~Lampis.
\newblock On the parameterized complexity of red-blue points separation.
\newblock {\em Journal of Computational Geometry}, 10(1):181--206, 2019.

\bibitem{cortes}
C.~Cort{\'e}s, J.~M. D{\'i}az-B{\'a}{\~n}ez, P.~P{\'e}rez-Lantero, C.~Seara,
  J.~Urrutia, and I.~Ventura.
\newblock Bichromatic separability with two boxes: A general approach.
\newblock {\em Journal of Algorithms}, 64(2--3):79--88, 2009.

\bibitem{cygan}
M.~Cygan, F.~V. Fomin, {\L}.~Kowalik, D.~Lokshtanov, D.~Marx, M.~Pilipczuk,
  M.~Pilipczuk, and S.~Saurabh.
\newblock {\em Parameterized Algorithms}.
\newblock Springer, 2015.

\bibitem{dobkin}
D.~P. Dobkin, D.~Gunopulos, and W.~Maass.
\newblock Computing the maximum bichromatic discrepancy, with applications to
  computer graphics and machine learning.
\newblock {\em Journal of Computer and System Sciences}, 52(3):453--470, 1996.

\bibitem{domfellows}
M.~Dom, M.~R. Fellows, and F.~A. Rosamond.
\newblock Parameterized complexity of stabbing rectangles and squares in the
  plane.
\newblock In {\em WALCOM}, volume 5431, pages 298--309. Springer, 2009.

\bibitem{domsikdar}
M.~Dom and S.~Sikdar.
\newblock The parameterized complexity of the rectangle stabbing problem and
  its variants.
\newblock In {\em Frontiers in Algorithmics, Second International Workshop (FAW
  2008)}, volume 5059 of {\em Lecture Notes in Computer Science}, pages
  288--299. Springer, 2008.

\bibitem{downey}
R.~G. Downey and M.~R. Fellows.
\newblock {\em Fundamentals of Parameterized Complexity}.
\newblock Texts in Computer Science. Springer, 2013.

\bibitem{eckstein}
J.~Eckstein, P.~L. Hammer, Y.~Liu, M.~Nediak, and B.~Simeone.
\newblock The maximum box problem and its application to data analysis.
\newblock {\em Computational Optimization and Applications}, 23(3):285--298,
  2002.

\bibitem{weighted}
J.~{Fern{\'a}ndez Goycoolea}, L.~H. Herrera, P.~P{\'e}rez-Lantero, and
  C.~Seara.
\newblock Weighted optimization with multiple axis-aligned rectangles, 2026.
\newblock arXiv preprint arXiv:2605.22690v2.

\bibitem{flumgrohe}
J.~Flum and M.~Grohe.
\newblock {\em Parameterized Complexity Theory}.
\newblock Texts in Theoretical Computer Science. An EATCS Series. Springer,
  Berlin, Heidelberg, 2006.

\bibitem{gkw}
P.~Giannopoulos, C.~Knauer, and S.~Whitesides.
\newblock Parameterized complexity of geometric problems.
\newblock {\em The Computer Journal}, 51(3):372--384, 2008.

\bibitem{kundu}
M.~Kundu, D.~Lokshtanov, S.~Nandi, S.~Saurabh, and K.~Singanporia.
\newblock Covering points with rectangular boundaries.
\newblock In {\em ESA 2026}, volume 388, pages 153:1--153:17, 2026.

\bibitem{marx05}
D.~Marx.
\newblock Efficient approximation schemes for geometric problems?
\newblock In G.~S. Brodal and S.~Leonardi, editors, {\em ESA 2005}, volume
  3669, pages 448--459. Springer, 2005.

\bibitem{marx07}
D.~Marx.
\newblock On the optimality of planar and geometric approximation schemes.
\newblock In {\em 48th Annual IEEE Symposium on Foundations of Computer Science
  (FOCS 2007)}, pages 338--348. IEEE, 2007.

\end{thebibliography}

\end{document}